\documentclass{article}
\usepackage[preprint,nonatbib]{neurips_2026}
\usepackage{amsmath,amssymb,amsthm,mathtools}
\usepackage{graphicx,booktabs,multirow,array,longtable}
\usepackage[backend=biber,style=numeric-comp,sorting=none,natbib=true,maxcitenames=2,maxbibnames=9]{biblatex}
\usepackage{microtype}
\usepackage{float}
\usepackage{hyperref}
\usepackage{xcolor}
\hypersetup{colorlinks=true,linkcolor=blue!45!black,citecolor=blue!40!black,urlcolor=blue!45!black}
\usepackage[T1]{fontenc}
\usepackage{courier}
\newtheorem{proposition}{Proposition}

\newcommand{\E}{\mathbb E}
\newcommand{\Var}{\operatorname{Var}}
\newcommand{\Cov}{\operatorname{Cov}}

\newcommand{\sigm}{\sigma}

\title{Beyond Pointwise Calibration: How Relative CTR Errors Shape Ad Auction Outcomes}
\author{Dongyue Xie\\
	Independent Researcher \\
	\texttt{dyxie@uchicago.edu} \\}
\begin{document}
\maketitle
\begin{abstract}
Calibrated click-through-rate (CTR) predictions enter ad auctions through bid-weighted scores, so global probability accuracy gives an incomplete view of ranking and pricing performance. Organizing elementary ranking and second-price cost-per-click (CPC) identities around differential log errors between competing ads shows explicitly how distortions in predicted CTR ratios drive winner flips and same-winner price errors. Controlled equal-RMSE shapes and simulated comparisons of fitted calibrators across different true CTR functions show that similar global RMSE can yield substantially different auction outcomes. For example, at the same global RMSE $0.001$ on a smooth nonlinear CTR curve, step isotonic regression (PAV) requires roughly 13 times more samples than a monotone B-spline while still incurring about 1.7 times higher winner-flip rates and CPC errors.
\end{abstract}
\section{Introduction}
\label{sec:intro}
In an ad auction, a CTR prediction contributes to both a
candidate's bid-weighted ranking score and the price to be charged.
Errors therefore matter through comparisons between candidates, not
only through their size on individual predictions. This connection
between prediction and auction objectives has motivated work on
calibration under selection and prediction refinement
\citep{mcmahan2012calibrated,sundararajan2016prediction}.

A useful practical question remains: if two fitted calibrators have
similar global probability root mean square error (RMSE, or equivalently, population Brier risk up to irreducible click variance), should their auction outcomes also be
similar? A common multiplicative error illustrates why probability accuracy
and auction behavior need not move together: it changes probability
RMSE while canceling from ranking and ratio prices. More generally,
the relevant quantity to answer this question is the difference between
competing candidates' log-probability errors that will be used throughout this paper. 

Post-hoc calibration methods, proper scoring rules, and reliability diagnostics are well established \citep{zadrozny2002transforming,niculescu2005predicting,gneiting2007proper,guo2017calibration,kull2017beta,dimitriadis2021stable,arrieta2022metrics}, and recent work examines when post-hoc calibration degrades log loss or provides downstream decision guarantees \citep{rossellini2025actionable,manokhin2026hurts}. In online advertising, prior work shows that standard prediction losses need not align with auction utility \citep{bax2012comparing,chapelle2015offline,hummel2017loss}, that global metrics can hide field-level miscalibration or diverge from auction profit \citep{pan2020field,liu2026fresh}, and studies calibrated information design, selection bias, and scale-calibrated ranking \citep{bergemann2022calibrated,fan2023calibration,yan2022scale,bai2023rcr}. Smooth isotonic and spline calibrators have also been proposed generally and for advertising \citep{jiang2011smooth,wu2012ispline,deng2020calibrating,gupta2021splines}. Using these existing calibrators as comparison objects, we isolate how fitted calibrators with similar global probability RMSE still produce different competing-ad CTR ratios, winner flips, and CPC errors.

In this paper, we organize elementary ranking and CPC identities around
{differential log error}, making the role of relative prediction
errors explicit. We then present a controlled equal-RMSE illustration and
a fitted-calibrator diagnostic that connect global accuracy to
local probability ratios. Finally, we compare seven fitted
calibrators across different sample sizes and four synthetic CTR functions, showing
that continuous threshold-linear PAV behaves much like discontinuous step
PAV, whereas monotone B-splines and Gaussian-smoothed PAV reduce both
label requirements and auction errors at comparable probability RMSE. All code to reproduce the experiments and figures is available at
\url{https://github.com/DongyueXie/ad-auction-calibration}.

\section{Error propagation in ad auctions}
\label{sec:theory}
Prior analyses connect CTR ratios to prediction refinement
\citep{sundararajan2016prediction} and bid-weighted ordering errors to
welfare \citep{lyu2023pairwise}. Here we express ranking and CPC changes
through differential log errors.

\subsection{Auction scores and relative CTR errors}
Consider a single-slot, second-price auction with no
reserve or additional price floor. Candidate
$i$ has a per-click bid $b_i>0$, a true CTR $p_i\in(0,1)$ for the given
request and position, and a predicted CTR $q_i\in(0,1)$. We hold the $K\ge2$ candidates and their bids fixed when comparing true and predicted scores:
\begin{equation}
  v_i=b_ip_i,\qquad \widehat v_i=b_iq_i.
\end{equation}
The oracle winner is $w=\arg\max_i v_i$ and the predicted winner is
$\widehat w=\arg\max_i\widehat v_i$.\footnote{All maximizations use one
fixed candidate priority order to break ties.} We define the two main quantities in this paper, log CTR error and the differential log error, as
\begin{equation}\label{eq:e}
  e_i=\log\frac{q_i}{p_i},\qquad
  D_{ij}=e_j-e_i=\log\frac{q_j/q_i}{p_j/p_i}.
\end{equation}
Thus $D_{ij}>0$ means that $j$'s CTR is overestimated relative to $i$'s.
Note that shared multiplicative errors cancel: if $q_i=cp_i$ for every candidate,
with all probabilities remaining in $(0,1)$, then $D_{ij}=0$. This
changes probability RMSE when $c\ne1$, but preserves ranking and the
CPC ratios below.

\subsection{Winner changes as margin crossings}
For each competitor $j\ne w$, define the oracle log-score margin
$m_{wj}=\log(v_w/v_j)\ge0$.
\begin{proposition}[Pairwise crossing and winner changes]\label{prop:ranking}
Candidate $j$ strictly outscores $w$ under the predicted scores if and
only if
\begin{equation}\label{eq:margin}
  D_{wj}>m_{wj}.
\end{equation}
The winner changes if and only if at least one competitor ranks ahead
of $w$, including ties resolved in that competitor's favor.\footnote{At
$D_{wj}=m_{wj}$, the predicted scores tie; the higher-priority candidate
ranks ahead.}
\end{proposition}
\begin{proof}
$\log(\widehat v_j/\widehat v_w)=\log(v_j/v_w)+e_j-e_w=D_{wj}-m_{wj}$.
\end{proof}
A small margin needs only a small relative overestimate to reverse the
ordering. Every competitor matters. The oracle runner-up has the
smallest margin, but another candidate may have a larger $D_{wj}$.

\begin{table}[htbp]
\centering\small
\caption{A two-ad example. CTR ordering is preserved, but bid-weighted
ranking reverses.}
\label{tab:auction-example}
\begin{tabular}{lrrrrr}
\toprule
Ad & Bid $b$ & True CTR $p$ & Predicted CTR $q$ & $bp$ & $bq$\\
\midrule
A & 2 & 0.10 & 0.10 & 0.20 & 0.20\\
B & 3 & 0.06 & 0.072 & 0.18 & 0.216\\
\bottomrule
\end{tabular}
\end{table}
In Table~\ref{tab:auction-example}, A is the oracle winner, but B's
relative overestimate crosses the margin:
$D_{AB}=\log(1.2)>\log(0.20/0.18)=m_{AB}$.
Although predicted CTRs retain the true CTR ordering, unequal bids
allow the auction ranking to change. Preserving CTR order alone is
therefore insufficient.

\subsection{CPC changes and price-setter switching}
We study CPC changes when the oracle and predicted rankings select the
same winner $w$. In a second-price auction, CPC equals the highest
competing score divided by the winner's CTR. The price setters under
true and predicted CTRs can differ:
\[
  r=\arg\max_{j\ne w}b_jp_j,\qquad
  \widehat r=\arg\max_{j\ne w}b_jq_j.
\]
The corresponding CPCs are
\begin{equation}\label{eq:cpcprices}
  C_p=\frac{b_rp_r}{p_w},\qquad
  C_q=\frac{b_{\widehat r}q_{\widehat r}}{q_w}.
\end{equation}
Related work studies selection-induced bias cancellation in CPC ratios
\citep{suzumura2022selection}.

\begin{proposition}[Same-winner CPC identity and bound]\label{prop:cpc}
Conditional on $\widehat w=w$, the CPC log error satisfies
\begin{equation}\label{eq:cpc}
 \log\frac{C_q}{C_p}
 =D_{wr}+\underbrace{\log\frac{b_{\widehat r}q_{\widehat r}}
                                  {b_rq_r}}_{T\ge0}.
\end{equation}
When the price setter is unchanged ($\widehat r=r$), $T=0$ and the
CPC log error equals $D_{wr}$. Allowing price-setter switching, it is
bounded by
\begin{equation}\label{eq:cpcbound}
 \left|\log\frac{C_q}{C_p}\right|
 \le\max_{j\ne w}|D_{wj}|.
\end{equation}
\end{proposition}
The proof is in Appendix~\ref{app:cpc}. Winner changes depend on
differential errors relative to auction margins. CPC changes also depend
on which competitor sets the price; global probability RMSE alone does
not determine either outcome. When the oracle top-two log errors have
equal means and a common fixed variance, higher correlation reduces
their mean squared differential error (Appendix~\ref{app:dependence}).

\subsection{Illustration: equal RMSE, different auction outcomes}
\label{sec:shapes}
We construct five individual log-error shapes
$e(s)=\log(q(s)/p(s))$: common scaling, a V shape, positive and negative
slopes, and a ripple. They represent shared error, tail-heavy relative
overprediction, directional distortions, and alternating local error. For a given score $s$, we use the smooth, increasing true CTR function
$p(s)=\sigm(-3.2+0.85s+0.35\sin(1.5s))$, where $\sigm$ is the logistic
function.
All predicted CTR functions are continuous and strictly increasing in this example.
We match their probability RMSE to $0.002$ and replay the same 128,000
auctions. The shapes, distinct simulation
data generation process, and independent matching checks are in Appendix~\ref{app:controlled}.

We report three metrics:
\begin{itemize}
\item Top-two relative error, $100\times \E|D_{wr}|$, measures CTR-ratio
  distortion between the oracle winner $w$ and runner-up $r$, ranked by $bp$.
\item Winner-flip rate, $100\times\Pr(\widehat w\ne w)$.
\item Same-winner CPC log-MAE,
  $100\times\E[|\log(C_q/C_p)|\mid\widehat w=w]$, measures pricing error
  when the winner is unchanged, allowing price-setter switching.
\end{itemize}

\begin{figure}[htbp]
\centering
\includegraphics[width=.98\linewidth]{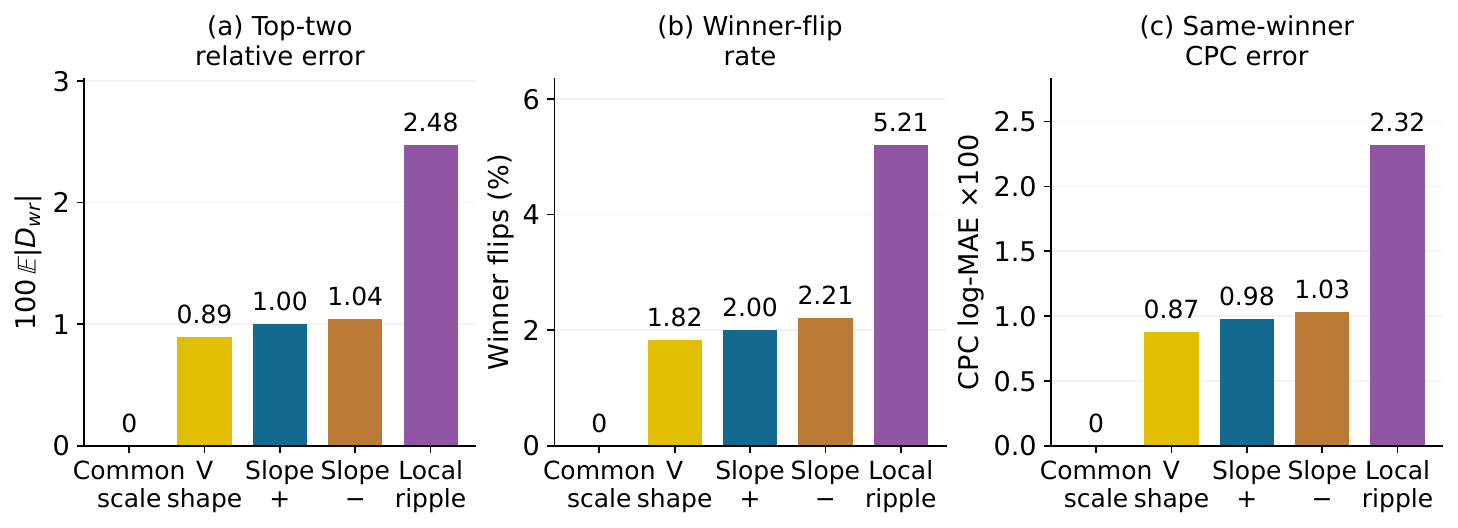}
\caption{Equal probability RMSE leaves different auction outcomes.
All five shapes have probability RMSE $0.002$. }
\label{fig:shapes-results}
\end{figure}

Common scaling leaves ranking and CPC unchanged. The ripple produces
larger relative errors and more winner flips than the slopes or V shape
(Figure~\ref{fig:shapes-results}). Conversely, the V shape has a sharp turn
at $s=0$, yet produces smaller distortions here than the smooth slopes and
ripple. Equal RMSE and visual smoothness therefore do
not order auction outcomes: the errors must be considered across actual
competitors and their margins.

\section{Calibration accuracy and auction outcomes}
\label{sec:spline}
We simulate click labels from a known true CTR function $p(s)$:
$Y\mid S=s\sim\mathrm{Bernoulli}(p(s))$. Calibrators use only the
simulated score--click pairs for fitting and tuning. The known true CTRs
allow us to evaluate their probability and auction errors. We consider
four CTR functions: Logistic, Wavy, Shoulder, and Kink
(Appendix~\ref{app:protocol}).

For each function, training size $N$ and seed, we generate $N$ training
pairs and fit seven methods: step isotonic regression via the
pool-adjacent-violators algorithm (PAV step), threshold-linear PAV,
block-center linear PAV, monotone piecewise cubic Hermite interpolation
(PCHIP) on PAV block centers, Gaussian-smoothed PAV, a monotone cubic
B-spline, and Platt scaling. The first five derive from the same PAV fit, using step predictions,
interpolation, or Gaussian smoothing. Gaussian smoothing and the spline
select hyperparameters
by Brier score on $N/4$ additional validation labels, shared between them.
The other methods use $N$ labels in total. Appendix~\ref{app:protocol}
defines their construction and tuning. Training scores are drawn uniformly on $[-1.5,1.5]$ and the auction score generator produces all candidate scores strictly inside $(-1.1,1.1)$. Evaluating only in the well-supported interior avoids boundary spiking and extrapolation artifacts at endpoints, which are typical for isotonic regression. This isolates how each calibrator's interior behavior, such as PAV's internal jumps and plateaus, affects auction outcomes.

Each fitted calibrator is evaluated on 14,000 auctions of 200 candidates using
the metrics in Section~\ref{sec:shapes}. We repeat this procedure for 30 seeds at
each of eight training sizes (10k--30M). Auction outcomes are averaged
within each fit, with CPC restricted to its same-winner subset, then
across fitted seeds. Probability RMSE is evaluated under the auction-score
distribution and also averaged across fits.

\subsection{Comparing methods across accuracy levels}
We use Wavy as a smooth, monotone nonlinear example here. Results for the other three
CTR functions are in Appendix~\ref{app:additional}. In Figure~\ref{fig:curves-wavy} the first panel gives
total sample size, and the others give auction errors versus mean RMSE. 

\begin{figure}[htbp]
\centering
\includegraphics[width=.98\linewidth]{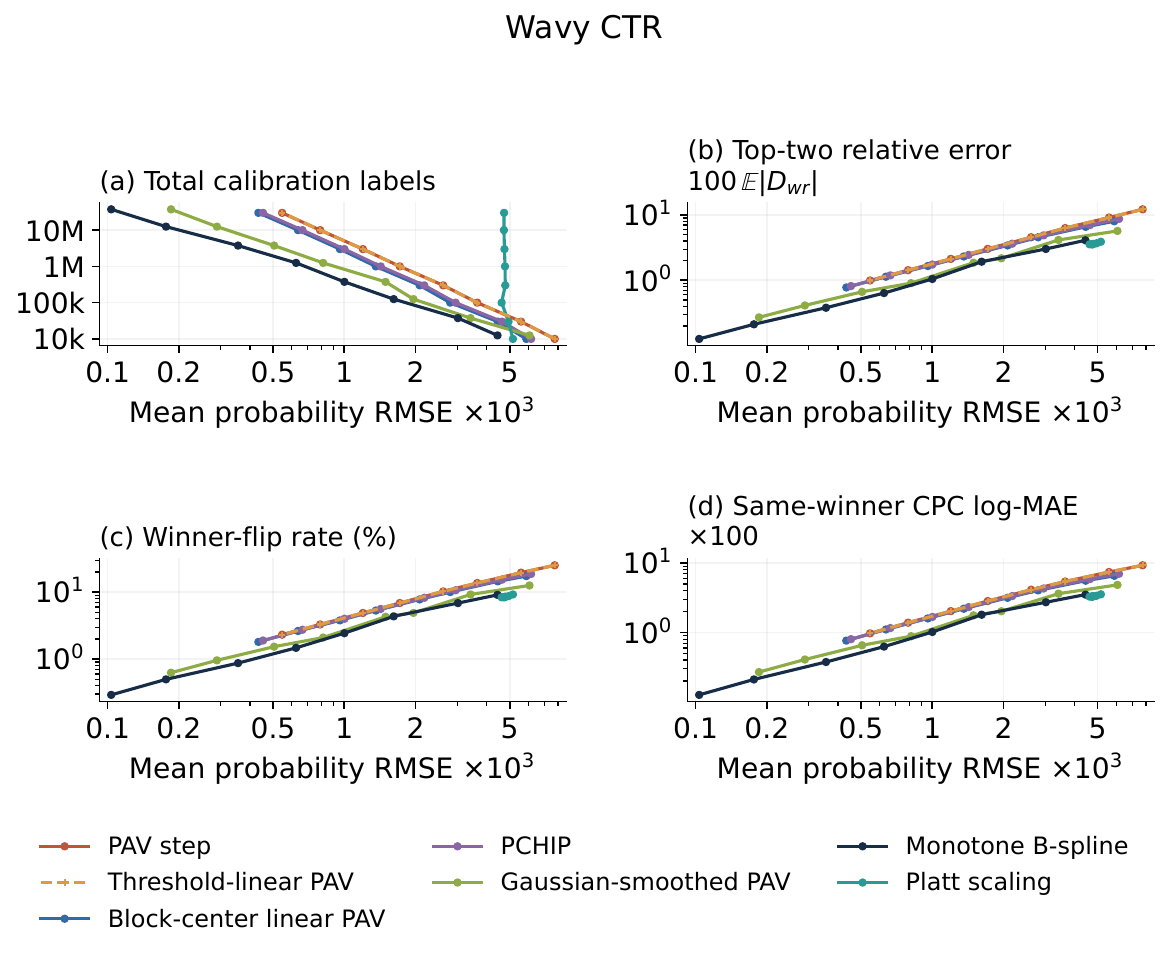}
\caption{Wavy: calibration sample sizes and auction outcomes versus mean
probability RMSE across eight training sizes and 30 fitted seeds.
Lines connect successive training sizes without imposing a fitted trend.}
\label{fig:curves-wavy}
\end{figure}

Figure~\ref{fig:curves-wavy} reveals substantial differences across
calibrators even at comparable global accuracy. Throughout the RMSE range,
continuous threshold-linear PAV nearly overlaps with discontinuous step
PAV, whereas smooth monotone B-splines and Gaussian-smoothed PAV achieve
both lower auction errors and much smaller label budgets. Interpolating
the mean curves at RMSE $0.001$, step PAV requires $5.07\text{M}$ total
labels compared to $0.38\text{M}$ for the monotone B-spline, yet still
incurs larger top-two relative errors ($1.79$ vs.\ $1.05$), winner-flip
rates ($4.11\%$ vs.\ $2.43\%$), and same-winner CPC log-MAEs ($1.72$ vs.\
$1.02$ in figure units; seed-bootstrap confidence intervals are reported
in Appendix~\ref{app:additional}).

These gaps follow directly from Section~\ref{sec:theory}: global
probability RMSE does not specify how differential log errors $D_{wj}$
compare against auction margins, nor how $D_{wr}+T$ distorts same-winner
prices, with top-two relative error summarizing part of this mechanism.
Finally, Platt scaling illustrates the bias--variance trade-off of
parametric calibration: it needs the fewest labels when correctly
specified under the Logistic truth, but stalls at high RMSE under
nonlinear truths such as Wavy because its sigmoid form cannot match the
underlying curve (Appendix~\ref{app:additional}).

\subsection{Understanding the gap through probability ratios}
\label{sec:isotonic}
Here we illustrate how two fitted calibration maps can produce very
different differential log errors $D_{ij}$ at the exact same probability
RMSE. Starting from a step PAV fit on Wavy ($N=80\text{k}$, one seed), we
apply Gaussian smoothing and select the bandwidth on the over-smoothed
(increasing-RMSE) branch using the known synthetic CTR so that the smoother
matches step PAV's population probability RMSE. This oracle-matched example
serves as an explanatory diagnostic, separate from the validation-tuned
curves in Section~\ref{sec:spline}.

\begin{figure}[htbp]
\centering
\includegraphics[width=.98\linewidth]{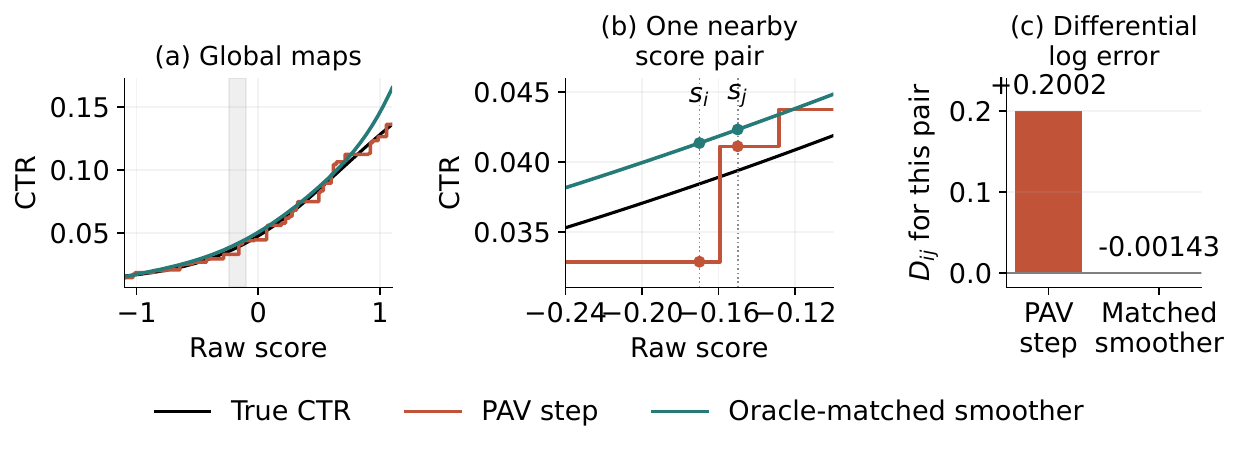}
\caption{A fitted calibrator illustration. (a) Step PAV and its
oracle-matched smoother both have population RMSE about $0.0033$.
(b) Two selected scores cross an internal PAV boundary.
(c) Signed differential log error $D_{ij}$ for that pair: zero means
an undistorted CTR ratio. This selected pair illustrates a mechanism,
not its population frequency or the aggregate top-two mean absolute error.}
\label{fig:isotonic-case}
\end{figure}

At the marked scores, the true CTR ratio is $1.025$. PAV predicts
$1.252$ and the smoother $1.023$, giving differential log errors about
$0.200$ and $-0.0014$. Although the smoother overpredicts both CTRs,
much of that error cancels in their ratio. PAV's transition distorts
the ratio. Its plateaus would even predict ratio one when true CTRs differ.
A ten-fit paired comparison also shows aggregate differences at matched
RMSE (Appendix~\ref{app:mechanism}). Appendix~\ref{app:step-errors}
analyzes how step discontinuities and plateaus drive local differential log
errors (Proposition~\ref{prop:variogram}) and why continuous
threshold-linear PAV can still behave like step PAV over practical score
gaps. 

\section{Discussion}
\label{sec:discussion}
Our results suggest caution against treating standard PAV-based isotonic
regression as a default calibrator in ad auctions, or judging calibrators
by global probability RMSE alone. Two predictors with comparable global
accuracy can produce very different competing-ad CTR ratios,
winner-flip rates, and same-winner CPC errors. Notably, scikit-learn's
continuous threshold-linear PAV behaves much like discontinuous step PAV
at realistic auction score gaps, whereas flexible smooth calibrators, such
as monotone B-splines and Gaussian-smoothed PAV, substantially reduce
both label requirements and auction distortions. At the same time,
smoothness is not sufficient on its own: misspecified parametric curves
(Platt scaling on nonlinear truths) and oscillatory smooth errors (the
controlled ripple) can still degrade auction performance.

The conclusions are subject to several limitations. Our experiments use
synthetic, single-slot, no-reserve auctions with simulated bids, CTRs and labels, and our pricing metric conditions on an
unchanged winner rather than measuring total realized revenue. The auction score is assumed to be a simple multiplication of CTR and bid. More fundamentally, true CTRs and
oracle auction margins are unobserved in production logs, so these
diagnostics cannot be computed by substituting binary click indicators
for probabilities.

Extending this framework to production settings suggests three natural
directions: incorporating richer auction and modeling components---such as
multi-slot layouts, reserve prices, profit- and relevance-constrained
ranking \citep{malgireddy2026profit}, dynamic value-based bidding
\citep{shao2026dynamic}, and multi-feature or user-sequence click and
conversion models beyond a single score
\citep{pan2020field,xie2026wayseq,xie2026query}; developing valid offline
estimators or randomized experiments to measure relative CTR distortions
from logged clicks; and testing how effectively auction-aware and
scale-calibrated training objectives
\citep{yan2022scale,lyu2023pairwise,bai2023rcr} or adaptive nonparametric
smoothers \citep{xie2025empirical} mitigate the differential-error
mechanisms identified here.

\clearpage
\printbibliography

@article{brier1950verification,
  author={Brier, Glenn W.}, title={Verification of Forecasts Expressed in Terms of Probability}, journal={Monthly Weather Review}, volume={78}, number={1}, pages={1--3}, year={1950}, doi={10.1175/1520-0493(1950)078<0001:VOFEIT>2.0.CO;2}}

@article{ayer1955empirical,
  title={An Empirical Distribution Function for Sampling with Incomplete Information}, author={Ayer, Miriam and Brunk, Hugh D. and Ewing, George M. and Reid, William T. and Silverman, Edward}, journal={Annals of Mathematical Statistics}, volume={26}, number={4}, pages={641--647}, year={1955}, doi={10.1214/aoms/1177728423}}

@inproceedings{zadrozny2002transforming,
  author={Zadrozny, Bianca and Elkan, Charles}, title={Transforming Classifier Scores into Accurate Multiclass Probability Estimates}, booktitle={Proceedings of the Eighth ACM SIGKDD International Conference on Knowledge Discovery and Data Mining}, pages={694--699}, year={2002}, doi={10.1145/775047.775151}}

@inproceedings{niculescu2005predicting,
  author={Niculescu-Mizil, Alexandru and Caruana, Rich}, title={Predicting Good Probabilities with Supervised Learning}, booktitle={Proceedings of the 22nd International Conference on Machine Learning}, pages={625--632}, year={2005}, doi={10.1145/1102351.1102430}}

@inproceedings{guo2017calibration,
  author={Guo, Chuan and Pleiss, Geoff and Sun, Yu and Weinberger, Kilian Q.}, title={On Calibration of Modern Neural Networks}, booktitle={Proceedings of the 34th International Conference on Machine Learning}, volume={70}, series={PMLR}, pages={1321--1330}, year={2017}, url={https://proceedings.mlr.press/v70/guo17a.html}}

@inproceedings{kull2017beta,
  author={Kull, Meelis and Silva Filho, Telmo and Flach, Peter}, title={Beta Calibration: A Well-Founded and Easily Implemented Improvement on Logistic Calibration for Binary Classifiers}, booktitle={Proceedings of the 20th International Conference on Artificial Intelligence and Statistics}, volume={54}, series={PMLR}, pages={623--631}, year={2017}, url={https://proceedings.mlr.press/v54/kull17a.html}}

@article{gneiting2007proper,
  author={Gneiting, Tilmann and Raftery, Adrian E.}, title={Strictly Proper Scoring Rules, Prediction, and Estimation}, journal={Journal of the American Statistical Association}, volume={102}, number={477}, pages={359--378}, year={2007}, doi={10.1198/016214506000001437}}

@article{dimitriadis2021stable,
  author={Dimitriadis, Timo and Gneiting, Tilmann and Jordan, Alexander I.}, title={Stable Reliability Diagrams for Probabilistic Classifiers}, journal={Proceedings of the National Academy of Sciences}, volume={118}, number={8}, pages={e2016191118}, year={2021}, doi={10.1073/pnas.2016191118}}

@article{arrieta2022metrics,
  author={Arrieta-Ibarra, Imanol and Gujral, Paman and Tannen, Jonathan and Tygert, Mark and Xu, Cherie}, title={Metrics of Calibration for Probabilistic Predictions}, journal={Journal of Machine Learning Research}, volume={23}, number={351}, pages={1--54}, year={2022}, url={https://www.jmlr.org/papers/v23/22-0658.html}}

@article{jiang2011smooth,
  author={Jiang, Xiaoqian and Osl, Melanie and Kim, Jihoon and Ohno-Machado, Lucila}, title={Smooth Isotonic Regression: A New Method to Calibrate Predictive Models}, journal={AMIA Joint Summits on Translational Science Proceedings}, pages={16--20}, year={2011}, url={https://pmc.ncbi.nlm.nih.gov/articles/PMC3248752/}}

@article{wu2012ispline,
  author={Wu, Yuan and Jiang, Xiaoqian and Kim, Jihoon and Ohno-Machado, Lucila}, title={I-spline Smoothing for Calibrating Predictive Models}, journal={AMIA Joint Summits on Translational Science Proceedings}, pages={39--46}, year={2012}, url={https://pmc.ncbi.nlm.nih.gov/articles/PMC3392066/}}

@article{fritsch1980monotone,
  author={Fritsch, F. N. and Carlson, R. E.}, title={Monotone Piecewise Cubic Interpolation}, journal={SIAM Journal on Numerical Analysis}, volume={17}, number={2}, pages={238--246}, year={1980}, doi={10.1137/0717021}}

@article{fritsch1984method,
  author={Fritsch, F. N. and Butland, J.}, title={A Method for Constructing Local Monotone Piecewise Cubic Interpolants}, journal={SIAM Journal on Scientific and Statistical Computing}, volume={5}, number={2}, pages={300--304}, year={1984}, doi={10.1137/0905021}}

@inproceedings{gupta2021splines,
  author={Gupta, Kartik and Rahimi, Amir and Ajanthan, Thalaiyasingam and Mensink, Thomas and Sminchisescu, Cristian and Hartley, Richard}, title={Calibration of Neural Networks using Splines}, booktitle={International Conference on Learning Representations}, year={2021}, url={https://openreview.net/forum?id=eQe8DEWNN2W}}

@article{hummel2017loss,
  author={Hummel, Patrick and McAfee, R. Preston}, title={Loss Functions for Predicted Click-Through Rates in Auctions for Online Advertising}, journal={Journal of Applied Econometrics}, volume={32}, number={7}, pages={1314--1328}, year={2017}, doi={10.1002/jae.2581}}

@misc{mcmahan2012calibrated,
  author={McMahan, H. Brendan and Muralidharan, Omkar}, title={On Calibrated Predictions for Auction Selection Mechanisms}, year={2012}, eprint={1211.3955}, archivePrefix={arXiv}, url={https://arxiv.org/abs/1211.3955}}

@inproceedings{lyu2023pairwise,
  author={Lyu, Boxiang and Feng, Zhe and Robertson, Zachary and Koyejo, Sanmi}, title={Pairwise Ranking Losses of Click-Through Rates Prediction for Welfare Maximization in Ad Auctions}, booktitle={Proceedings of the 40th International Conference on Machine Learning}, series={PMLR}, volume={202}, pages={23239--23263}, year={2023}, url={https://proceedings.mlr.press/v202/lyu23b.html}}

@inproceedings{bai2023rcr,
  author={Bai, Aijun and Jagerman, Rolf and Qin, Zhen and Yan, Le and Kar, Pratyush and Lin, Bing-Rong and Wang, Xuanhui and Bendersky, Michael and Najork, Marc}, title={Regression Compatible Listwise Objectives for Calibrated Ranking with Binary Relevance}, booktitle={Proceedings of the 32nd ACM International Conference on Information and Knowledge Management}, pages={4502--4508}, year={2023}, doi={10.1145/3583780.3614712}}

@inproceedings{fan2023calibration,
  author={Fan, Yewen and Si, Nian and Zhang, Kun}, title={Calibration Matters: Tackling Maximization Bias in Large-Scale Advertising Recommendation Systems}, booktitle={International Conference on Learning Representations}, year={2023}, url={https://openreview.net/forum?id=wzlWiO_WY4}}

@inproceedings{bergemann2022calibrated,
  author={Bergemann, Dirk and Duetting, Paul and Paes Leme, Renato and Zuo, Song}, title={Calibrated Click-Through Auctions}, booktitle={Proceedings of the ACM Web Conference 2022}, pages={47--57}, year={2022}, doi={10.1145/3485447.3512050}, url={https://cowles.yale.edu/sites/default/files/2022-08/p1771.pdf}}

@article{pedregosa2011scikit,
  author={Pedregosa, Fabian and others}, title={Scikit-learn: Machine Learning in Python}, journal={Journal of Machine Learning Research}, volume={12}, pages={2825--2830}, year={2011}, url={https://www.jmlr.org/papers/v12/pedregosa11a.html}}

@misc{platt1999probabilistic,
  author={Platt, John C.}, title={Probabilistic Outputs for Support Vector Machines and Comparisons to Regularized Likelihood Methods}, year={1999}, note={Microsoft Research manuscript, March 26, 1999; manuscript version cited}, url={https://home.cs.colorado.edu/~mozer/Teaching/syllabi/6622/papers/Platt1999.pdf}}

@inproceedings{berta2024roc,
  author={Berta, Eug\`ene and Bach, Francis and Jordan, Michael}, title={Classifier Calibration with ROC-Regularized Isotonic Regression}, booktitle={Proceedings of the 27th International Conference on Artificial Intelligence and Statistics}, series={Proceedings of Machine Learning Research}, volume={238}, pages={1972--1980}, year={2024}, url={https://proceedings.mlr.press/v238/berta24a.html}}

@inproceedings{rossellini2025actionable,
  author={Rossellini, Raphael and Soloff, Jake A. and Barber, Rina Foygel and Ren, Zhimei and Willett, Rebecca}, title={Can a Calibration Metric Be Both Testable and Actionable?}, booktitle={Proceedings of the 38th Conference on Learning Theory}, series={Proceedings of Machine Learning Research}, volume={291}, pages={4937--4972}, year={2025}, url={https://proceedings.mlr.press/v291/rossellini25a.html}}

@article{sundararajan2016prediction,
  author={Sundararajan, Mukund and Talgam-Cohen, Inbal}, title={Prediction and Welfare in Ad Auctions}, journal={Theory of Computing Systems}, volume={59}, number={4}, pages={664--682}, year={2016}, doi={10.1007/s00224-016-9679-z}}

@inproceedings{manokhin2026hurts,
  author={Manokhin, Valery and Gr{\o}nhaug, Daniel}, title={When Post-Hoc Calibration Hurts: Platt Scaling and Isotonic Regression on Modern Tabular Models}, booktitle={Proceedings of the Fifteenth Symposium on Conformal and Probabilistic Prediction with Applications}, series={Proceedings of Machine Learning Research}, volume={329}, pages={378--381}, year={2026}, url={https://proceedings.mlr.press/v329/manokhin26a.html}}

@inproceedings{chapelle2015offline,
  author={Chapelle, Olivier},
  title={Offline Evaluation of Response Prediction in Online Advertising Auctions},
  booktitle={Proceedings of the 24th International Conference on World Wide Web Companion},
  pages={919--922}, year={2015}, doi={10.1145/2740908.2742566},
  url={https://archives.iw3c2.org/www2015/documents/proceedings/companion/p919.pdf}}

@misc{suzumura2022selection,
  author={Suzumura, Shinya and Abe, Hitoshi},
  title={An Analysis of Selection Bias Issue for Online Advertising},
  year={2022}, eprint={2206.03853}, archivePrefix={arXiv},
  url={https://arxiv.org/abs/2206.03853}}

@inproceedings{deng2020calibrating,
  author={Deng, Chao and Wang, Hao and Tan, Qing and Xu, Jian and Gai, Kun},
  title={Calibrating User Response Predictions in Online Advertising},
  booktitle={Machine Learning and Knowledge Discovery in Databases: Applied Data Science Track (ECML PKDD 2020)},
  series={Lecture Notes in Computer Science},
  volume={12460},
  pages={208--223}, year={2021}, doi={10.1007/978-3-030-67667-4_13}}

@inproceedings{yan2022scale,
  author={Yan, Le and Qin, Zhen and Wang, Xuanhui and Bendersky, Michael and Najork, Marc},
  title={Scale Calibration of Deep Ranking Models},
  booktitle={Proceedings of the 28th ACM SIGKDD Conference on Knowledge Discovery and Data Mining},
  pages={4300--4309}, year={2022}, doi={10.1145/3534678.3539072}}

@inproceedings{pan2020field,
  author={Pan, Feiyang and Ao, Xiang and Tang, Pingzhong and Lu, Min and Liu, Dapeng and Xiao, Lei and He, Qing},
  title={Field-aware Calibration: A Simple and Empirically Strong Method for Reliable Probabilistic Predictions},
  booktitle={Proceedings of The Web Conference 2020},
  pages={729--739}, year={2020}, doi={10.1145/3366423.3380154}}

@article{bax2012comparing,
  author={Bax, Eric and Kuratti, Anand and McAfee, R. Preston and Romero, Julian},
  title={Comparing Predicted Prices in Auctions for Online Advertising},
  journal={International Journal of Industrial Organization},
  volume={30}, number={1}, pages={80--88}, year={2012}, doi={10.1016/j.ijindorg.2011.06.001}}

@misc{liu2026fresh,
  author={Liu, Rui},
  title={How Much Fresh Data Should CTR Recalibration Use? A Temporal Evaluation of Post-hoc Calibration},
  year={2026}, eprint={2610.33168}, archivePrefix={arXiv},
  url={https://arxiv.org/abs/2610.33168}}

@inproceedings{malgireddy2026profit,
  author={Malgireddy, Manavender and Xie, Dongyue and Kolbin, Sergey and Zimmer, Kurt and Mosmer, Masoum and Phelps, Patrick},
  title={Profit Aware Ad Ranking with Relevance Constraint},
  booktitle={Computational Advertising (AdKDD 2025)},
  series={Communications in Computer and Information Science},
  volume={2796},
  pages={71--84}, year={2026}, doi={10.1007/978-3-032-16358-5_6}}

@article{xie2025empirical,
  author={Xie, Dongyue},
  title={Empirical Bayes Trend Filtering Through a Variational Inference Framework},
  journal={Transactions on Machine Learning Research},
  year={2025}, url={https://openreview.net/forum?id=AHTz2mTlKk}}

@misc{xie2026query,
  author={Xie, Dongyue and Kolbin, Sergey and Malgireddy, Manavender and Shcherbak, Iurii and Tang, Weixing and Jain, Arushi and Shao, Wanchen and Zimmer, Kurt and Affandi, Raja Hafiz and Lindsay, Matt},
  title={Query- and Candidate-Aware Long User Sequence Modeling for Sponsored Product Ranking in Search},
  year={2026}, eprint={2611.11675}, archivePrefix={arXiv},
  url={https://arxiv.org/abs/2611.11675}}

@inproceedings{shao2026dynamic,
  author={Shao, Wanchen and Gadam, Aditya and Xie, Dongyue and Zimmer, Kurt and Lindsay, Matt and Kolbin, Sergey and Zhao, Jinjin and Ruvini, Jean-David},
  title={Dynamic Bidding for Sponsored Products: Value-Based Bid Scaling with Per-SKU Normalization},
  booktitle={AdKDD Workshop on Artificial Intelligence for Advertising},
  year={2026}, url={http://papers.adkdd.org/2026/papers/adkdd26-shao-dynamic.pdf}}

@inproceedings{xie2026wayseq,
  author={Xie, Dongyue and Kolbin, Sergey and Malgireddy, Manavender and Shcherbak, Iurii and Tang, Weixing and Jain, Arushi and Shao, Wanchen and Zimmer, Kurt and Affandi, Raja Hafiz and Lindsay, Matt},
  title={WaySeq: Production Lessons from User Sequence Modeling for Sponsored Product Click and Conversion Prediction},
  booktitle={AdKDD Workshop on Artificial Intelligence for Advertising},
  year={2026}}
\clearpage
\appendix
\section{Essential theory}\label{app:proofs}
\subsection{Same-winner CPC identity and bound}\label{app:cpc}
For Proposition~\ref{prop:cpc}, insert the predicted score of the oracle
price setter into the log price ratio:
\[
 \log\frac{C_q}{C_p}
 =\log\frac{\widehat v_{\widehat r}}{\widehat v_r}
  +\log\frac{\widehat v_r}{v_r}-\log\frac{q_w}{p_w}
 =T+D_{wr}.
\]
By definition, $\widehat v_{\widehat r}\ge\widehat v_r$, so $T\ge0$.
For the bound, write
\[
 \frac{C_q}{C_p}
 =\frac{\max_{j\ne w}\{v_j\exp(D_{wj})\}}
        {\max_{j\ne w}v_j}.
\]
This ratio lies between $\min_{j\ne w}\exp(D_{wj})$ and
$\max_{j\ne w}\exp(D_{wj})$. Taking logs gives
\eqref{eq:cpcbound}.

\subsection{Selected-pair error dependence}\label{app:dependence}
Across auctions, the oracle-selected winner and runner-up $(w,r)$ vary.
Conditional on a fixed fitted predictor, assume their log errors have
finite second moments. Expanding the squared difference gives
\begin{align}\label{eq:dependence}
 \E[D_{wr}^2]&=\Var(e_r)+\Var(e_w)-2\Cov(e_r,e_w)\\
 &\quad+\bigl(\E[e_r]-\E[e_w]\bigr)^2.\nonumber
\end{align}
If the selected errors have equal means, a common positive variance
$\sigma_e^2$, and correlation $\rho$, then
\begin{equation}\label{eq:rho}
 \E[D_{wr}^2]=2\sigma_e^2(1-\rho).
\end{equation}
These are moments of the oracle-selected pair, not of an arbitrary
candidate. Equal global probability RMSE does not imply equal selected
log-error moments. Correlation alone does not determine crossing
probabilities or CPC errors: signed tails, margin dependence,
price-setter switching, and other challengers also matter.

\subsection{Local relative errors of step and continuous maps}\label{app:step-errors}
Define $e_g(s)=\log[g(s)/p(s)]$ and
$D_g(s_1,s_2)=e_g(s_2)-e_g(s_1)$.
Let a fixed positive, right-continuous stepwise estimate $g$ have finitely many interior jumps at $t_k$, with log jump sizes $J_k=\log[g(t_k^+)/g(t_k^-)]$, and assume the true $p$ is positive with Lipschitz $\log p$. For $s_1<s_2$, the differential error of step PAV obeys the \emph{exact} identity
\begin{equation}\label{eq:stepidentity}
 D_g(s_1,s_2)=\sum_{t_k\in(s_1,s_2]}J_k-\bigl(\log p(s_2)-\log p(s_1)\bigr).
\end{equation}
This exposes two mechanisms. For a very close pair straddling a knot $t_k$, the estimated log ratio can retain the nonvanishing jump $J_k$. Within a plateau, the predicted CTR ratio is exactly one even though the true CTR ratio need not be one; $D_g=-[\log p(s_2)-\log p(s_1)]$.

\begin{proposition}[Fixed-estimator small-gap behavior]\label{prop:variogram}
Let $S$ have compact support strictly inside the prediction domain and density $f$ continuously differentiable near each knot. Assume no support endpoint is a knot. For a fixed positive step fit with finitely many separated knots and $h\downarrow0$,
\begin{equation}\label{eq:variogram}
 V_g(h)=\E[(e_g(S+h)-e_g(S))^2]
 =h\sum_k f(t_k)J_k^2+O(h^2).
\end{equation}
For a positive calibrator $g$ with Lipschitz $\log g$ (and the same assumption on $p$), $V_g(h)=O(h^2)$.
\end{proposition}
\begin{proof}
If $(S,S+h]$ contains a single jump at $t_k$, \eqref{eq:stepidentity} gives $D=J_k+O(h)$ uniformly in that neighborhood. The probability of such a crossing is $\int_{t_k-h}^{t_k}f(s)\,ds=h f(t_k)+O(h^2)$. Away from jumps, $D=O(h)$ by the Lipschitz bound on $\log p$. The finite separated knots allow the contributions to be summed. Under Lipschitz $\log g$ and $\log p$, every differential error is $O(h)$, giving squared expectation $O(h^2)$.
\end{proof}
For a fixed threshold-linear interpolator, the mathematical $h\to0$ behavior is also $O(h^2)$ because it is continuous and piecewise Lipschitz. It can nevertheless behave almost like a step over \emph{practically observed} $h$ larger than its extremely narrow ramps. Importantly, the constants and convergence regimes of Proposition~\ref{prop:variogram} are fit-specific; the proposition is \emph{not} a finite-sample minimax comparison or a theorem that step PAV is always worse at every gap.

\section{Methods, truth functions, and simulation protocol}
\label{app:protocol}
\subsection{True CTR functions and data}
\begin{figure}[htbp]
\centering\includegraphics[width=.98\linewidth]{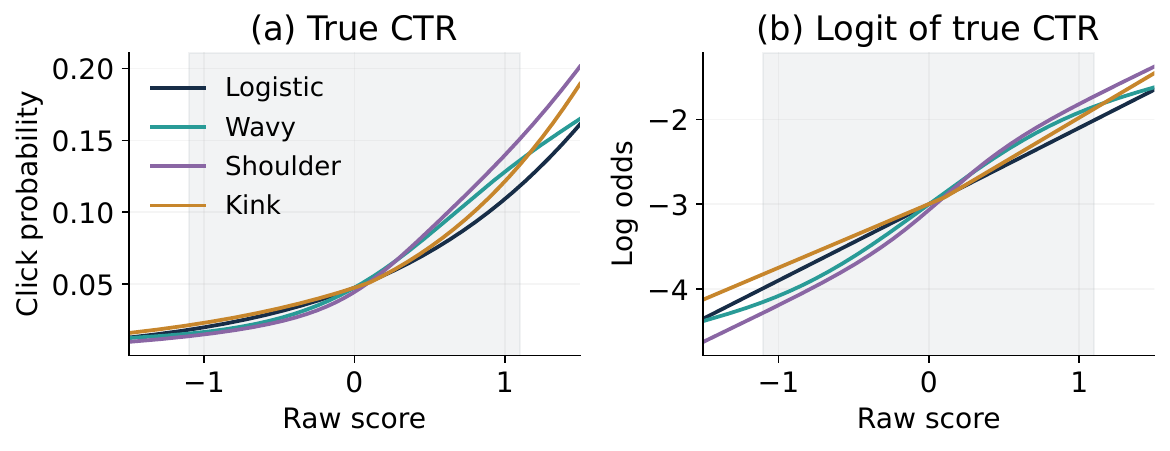}
\caption{The four fitted-study truths. The full horizontal range is
training support $[-1.5,1.5]$; shading marks auction support $(-1.1,1.1)$.
The right panel shows logits, revealing the varying slopes and kink.}
\label{fig:truth-functions}
\end{figure}

For fitted calibrators, $p(s)=\sigm(z(s))$, where
$\sigm(z)=(1+\exp(-z))^{-1}$ is the logistic sigmoid:
\begin{align}
 z_{\mathrm{Logistic}}(s)&=-3+0.9s,\\
 z_{\mathrm{Wavy}}(s)&=-3+0.9s+0.2\sin(2s),\\
 z_{\mathrm{Shoulder}}(s)&=-3+0.85s+0.35\tanh(2(s-0.1)),\\
 z_{\mathrm{Kink}}(s)&=-3+0.75s+0.3(s-0.1)_+.
\end{align}
Logistic has a linear logit and belongs to the Platt model family.
Wavy has a smoothly varying slope; Shoulder has a smooth local change
in slope; Kink is continuous with a change in derivative. All are
strictly increasing on the training domain. Figure~\ref{fig:truth-functions}
shows both probabilities and logits, making the departures from a
linear logit visible. These cases vary the shape of a score-to-CTR
relationship; they do not represent private production data.

Training scores are independent Uniform$[-1.5,1.5]$, followed by
independent Bernoulli clicks with success probability $p(S)$. The design
imposes $p_X(X)=p(S)$: score calibration has no omitted-feature error here.
For each test request $a$, draw
\begin{equation}\label{eq:scoregen}
\begin{aligned}
 &U_a\sim\mathrm{Unif}[-1.2,1.2],\quad
 \epsilon_{ai}\sim N(0,0.55^2),\\
 &S_{ai}=1.1\tanh((U_a+\epsilon_{ai})/1.6),\quad
 \log b_{ai}\sim N(0,0.5^2).
\end{aligned}
\end{equation}
Noise and bids are independent across candidates and of $U_a$.
Candidates share request-level score variation. Auction scores are
strictly within $(-1.1,1.1)$, separated from training endpoints by $0.4$;
no auctions or fitted seeds are removed after evaluation.

\subsection{Seven calibration methods}
Every method uses only observed score--click pairs for fitting. These
are established representations or model families, not proposed algorithms.

\begin{enumerate}
\item PAV step fits isotonic least squares by the pool-adjacent-violators
algorithm \citep{ayer1955empirical,zadrozny2002transforming}. Sorted
observations are pooled into blocks with constant probabilities.
Prediction boundaries are midpoints between adjacent observed scores
belonging to different blocks. The map is nondecreasing and discontinuous.
ROC-focused properties of isotonic calibration are studied by
\citet{berta2024roc}; here the downstream scores also contain bids.

\item Threshold-linear PAV uses scikit-learn's isotonic threshold points
\citep{pedregosa2011scikit}. It linearly joins adjacent observed-score
thresholds while retaining flat regions. It is continuous, but transitions
between blocks can occupy extremely narrow score intervals.

\item Block-center linear PAV linearly interpolates the mean score and fitted
probability of each pooled PAV block. It spreads transitions across block
centers rather than adjacent threshold observations. This changes both
plateaus and transitions relative to threshold-linear PAV. A related smoothed
isotonic method uses binning and interpolation between pooled-bin range
midpoints \citep{deng2020calibrating}; ours uses unbinned PAV blocks and
their mean observed scores.

\item PCHIP uses the same block centers and heights with shape-preserving
piecewise cubic Hermite interpolation \citep{fritsch1980monotone,fritsch1984method}.
It is monotone and $C^1$ between the outer centers. Smooth isotonic calibration using PCHIP already
appears in \citet{jiang2011smooth}; our comparison examines auction errors.

\item Gaussian-smoothed PAV convolves the fitted step map with a Gaussian
kernel. Validation Brier score selects among bandwidth $0.00005$ and
34 geometrically spaced values from $0.002$ to $0.85$. A normalized,
nonnegative sampled kernel, truncated at eight bandwidths, is applied
by linear FFT convolution with constant extension of the step map.
Predictions interpolate a 32,769-point grid on $[-3,3]$.
This positive-kernel implementation preserves monotonicity.

\item Monotone cubic B-spline is fitted independently of PAV:
\begin{equation}\label{eq:spline}
 q_\theta(s)=\sigm\!\left(\sum_{k=1}^{J}c_k B_{k,3}(s)\right),
 \qquad c_1\le\cdots\le c_J.
\end{equation}
Ordered coefficients imply a nondecreasing logit curve. Observed-label
Brier loss is minimized with a penalty on changes in coefficient
increments. Validation chooses 5 or 13 equally spaced interior knots
and penalty $\lambda\in\{0,10^{-8},10^{-7},10^{-6},10^{-5},10^{-4}\}$.
The penalty is $\lambda\sum_{k=2}^{J-1}(c_{k+1}-2c_k+c_{k-1})^2$,
with $c_1\in[-10,1]$ and increments $c_{k+1}-c_k\in[0,3]$.
Training counts and clicks are aggregated by nearest point on a
4,001-point grid over $[-1.5,1.5]$; PAV sees continuous scores.
The fixed solver uses L-BFGS-B on nonnegative coefficient increments,
initialized at the fixed linear vector $c^{(0)}_k = -3 + 0.9 s_k$ over
equally spaced points $s_k \in [-1.5, 1.5]$, with
maximum 450 iterations, objective tolerance $10^{-13}$ and gradient
tolerance $10^{-10}$. Because the Brier objective in logit space is
non-convex, we audited initialization sensitivity across 80 settings (all
four truths, $N\in\{10^4, 10^5, 3\times 10^5, 10^6\}$, five seeds) using
purely data-driven initializations (constant empirical log-odds and the
fitted Platt line) as well as a zero vector; all converged with zero
failures and showed no favorable bias toward the fixed start (median
maximum prediction difference $\approx 4\times 10^{-7}$, indistinguishable
mean curves for $N\ge 3\times 10^5$). Smooth monotone and spline calibration have prior literature
\citep{wu2012ispline,gupta2021splines}, and adaptive nonparametric
smoothing methods such as empirical Bayes trend filtering
\citep{xie2025empirical} offer related ways to capture varying slopes or
kinks; this particular baseline and its numerical settings are specified
in the accompanying code.

\item Platt scaling uses $q(s)=\sigm(as+c)$
\citep{platt1999probabilistic,niculescu2005predicting}. We fit the sigmoid
form by unpenalized Bernoulli log loss on the original binary labels,
with $a\ge0$ to retain the score order. No validation tuning is used. The convex objective uses exact continuous scores,
chunked for memory efficiency; this is not score binning. The solver
is L-BFGS-B with maximum 250 iterations and objective/gradient tolerances
$10^{-14}$/$10^{-10}$, with at most 50 line-search steps. The Logistic truth is correctly specified;
the other three truths generally are not.
\end{enumerate}

Maps are nondecreasing, not necessarily strictly increasing. Where
required, predictions are clipped to $[10^{-8},1-10^{-8}]$ before logs.
Step PAV extends outer block levels; threshold-linear PAV clips to its outer
threshold values; block-center linear PAV and PCHIP extend outer-center values
constantly. Spline and Platt inputs are clipped to training support.
For Gaussian smoothing, the step map is extended before convolution;
the final smoothed map need not become constant at $s=\pm1.5$.
Evaluation uses the prespecified interior support throughout.

\subsection{Tuning, replication, and metrics}
The fitted study uses training sizes
$N\in\{10^4,3\!\times\!10^4,10^5,3\!\times\!10^5,10^6,3\!\times\!10^6,10^7,3\!\times\!10^7\}$,
30 seeds 4101--4130 per truth and size, and 14,000 test auctions of
200 candidates per fitted seed. This gives 960 settings and 6,720
method evaluations. Wavy was selected as the main illustrative case prior
to evaluation; the other three truths are fully reported in
Appendix~\ref{app:additional}.

Gaussian and spline share a separate sample of $N/4$ validation score--click
pairs from the auction distribution, generated in requests of up to 200
candidates. Requests are independent; scores within a request share $U_a$.
This sample is independent of training and test. Its marginal differs from
the uniform training distribution by design. They select hyperparameters
using labels alone, with no bids, oracle CTRs or auction outcomes.
The four PAV representations and Platt use no validation labels.
Reported total calibration labels are $1.25N$ for tuned methods and
$N$ otherwise; computation is not held fixed.

Methods share the exact training draws at a given truth/$N$/seed.
Auction draws and bids are shared across methods and $N$ within a seed.
Training RNG depends on $N$, so different-size training samples are
not nested; validation RNG depends on truth and seed only, so validation
samples are nested prefixes across $N$. Local generators make results independent of worker order.
Dataset hashes and selected hyperparameters are retained with each fit.

For a fitted map $q$, probability accuracy is
$R(q)=\sqrt{\E_S[(q(S)-p(S))^2]}$ under the auction-score marginal.
The plotted quantity is $\E_{\mathrm{fit}}[R(q)]$, not the RMSE of an
averaged map or $\sqrt{\E_{\mathrm{fit}}[R(q)^2]}$. Quadrature uses
6,001 score points and the marginal density obtained from
\eqref{eq:scoregen}; independent test scores audit it. Probability RMSE
is simulation accuracy against $p$, not ECE or observed-click RMSE.
The binary Brier score $\E[(q(S)-Y)^2]$ \citep{brier1950verification} is used for tuning:
under this DGP, its population risk equals probability MSE plus
$\E[p(S)(1-p(S))]$ on the same score distribution.

Metrics follow Section~\ref{sec:shapes}. Relative error and flips use
all auctions; CPC error is averaged only over unchanged-winner auctions,
allowing price-setter switching. Each fit contributes
equally to the across-seed mean, regardless of its same-winner count.
A fit with no eligible auctions has undefined CPC error, never zero.
Across the fitted-study evaluations, the same-winner subset contains 8,425--14,000 of 14,000 auctions per fit. All fitted seeds have defined CPC errors. The reproducibility files record counts for every method, size and seed.

Fitted seeds define
the unit of uncertainty; saved summaries give means, SDs and 95\%
$t$-intervals. Equal-$N$ paired differences and full fit-level results
are provided separately. Figures retain mean curves for readability.

Common-RMSE values, when reported, use bracketed interpolation on
successive mean-curve segments in log coordinates. A missing or nonunique
crossing is flagged, not extrapolated or forced monotone. These estimates
are not independent matching confirmations or per-fit controls.
No seed is selected for achieving a particular RMSE.

\subsection{Controlled illustration protocol}
\label{app:controlled}
\begin{figure}[htbp]
\centering\includegraphics[width=.98\linewidth]{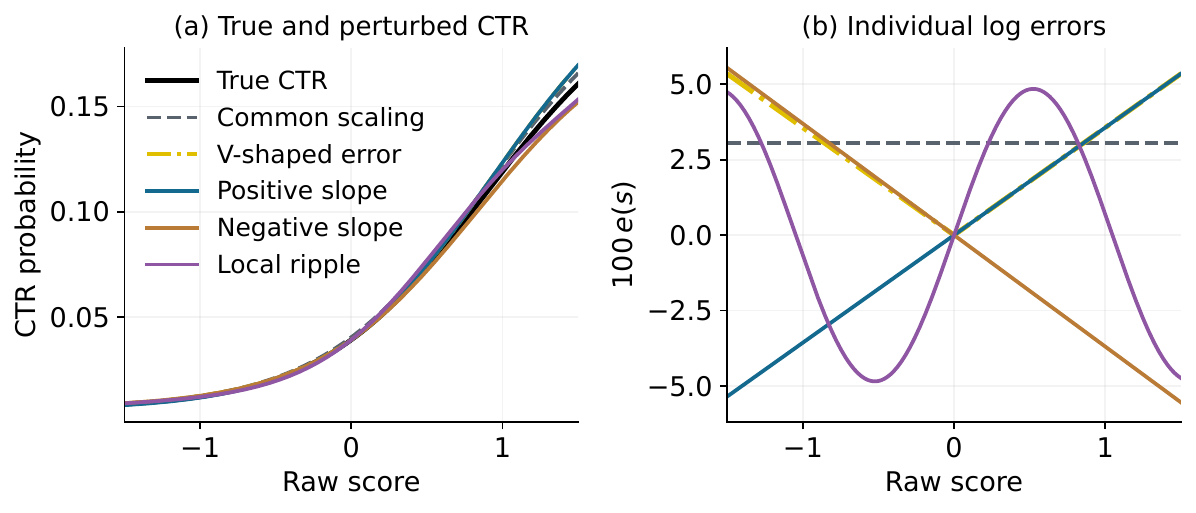}
\caption{The five controlled predictions and their individual log errors
at matched probability RMSE 0.002. Error-shape names refer to
$e(s)=\log(q(s)/p(s))$; all probability maps remain increasing.}
\label{fig:shapes-curves}
\end{figure}

The theory illustration uses a separate truth and score generator:
\begin{align}
 p(s)&=\sigm(-3.2+0.85s+0.35\sin(1.5s)),\\
 S_{ai}&=1.5\tanh((U_a+\epsilon_{ai})/1.6),
 \quad U_a\sim\mathrm{Unif}[-1.2,1.2],\quad \epsilon_{ai}\sim N(0,0.55^2).
\end{align}
Bids again have independent lognormal distribution with log SD 0.5.
For $q_h(s)=p(s)\exp(\alpha_h h(s))$, the five individual log-error shapes
use $h(s)=1, |s|/1.5, s/1.5, -s/1.5,\sin(3s)$, respectively.
Each amplitude is separately selected for probability RMSE 0.002 using
550,000 independent design scores and checked on another 1.1 million.
All maps are legal, continuous and strictly increasing on $(-1.5,1.5)$.
Figure~\ref{fig:shapes-curves} displays the five perturbed CTR curves and
their individual log errors at matched probability RMSE $0.002$.
A V-shaped log error has a cusp, not a jump; its tail behavior describes
relative error, not regional probability RMSE.

Eight seeds, each with 16,000 auctions and 200 candidates, give 128,000
paired auctions per shape. Relative error and flips use all auctions.
Here CPC uses the shape-specific unchanged-winner subset,
$100\E[|\log(C_q/C_p)|\mid\widehat w=w]$, still allowing
price-setter switching, as in the fitted study. Additional targets
0.001/0.004 and complete audits are
retained in the data rather than repeated in tables.

\clearpage
\section{Additional experimental results}
\label{app:additional}
Table~\ref{tab:curve-uncertainty} reports uncertainty for the Wavy comparison
at mean probability RMSE $0.001$. We resample the 30 fitted seeds 10,000
times, sharing seed multiplicities across methods and training sizes,
and recompute the mean curves and bracketed interpolation each time.
All resamples have unique crossings for both methods. The pointwise
intervals describe uncertainty in this mean-curve comparison; they do
not hold individual fitted maps' RMSE fixed.

\begin{table}[htbp]
\centering\small
\caption{Wavy at mean RMSE $0.001$: estimates with 95\% seed-bootstrap
intervals in brackets. Labels include validation; errors use
Figure~\ref{fig:curves-wavy}'s units. The last row is the paired difference.}
\label{tab:curve-uncertainty}
\begin{tabular}{lrrrr}
\toprule
Method & Labels (M) & $100\E|D_{wr}|$ & Flips (\%) & CPC log-MAE$\times100$\\
\midrule
Step PAV & \shortstack{$5.07$\\{\scriptsize $[4.82, 5.31]$}} & \shortstack{$1.79$\\{\scriptsize $[1.78, 1.80]$}} & \shortstack{$4.11$\\{\scriptsize $[4.06, 4.17]$}} & \shortstack{$1.72$\\{\scriptsize $[1.71, 1.73]$}}\\[3pt]
Monotone spline & \shortstack{$0.38$\\{\scriptsize $[0.29, 0.51]$}} & \shortstack{$1.05$\\{\scriptsize $[0.94, 1.16]$}} & \shortstack{$2.43$\\{\scriptsize $[2.18, 2.69]$}} & \shortstack{$1.02$\\{\scriptsize $[0.92, 1.12]$}}\\[3pt]
Step $-$ spline & \shortstack{$4.69$\\{\scriptsize $[4.40, 4.95]$}} & \shortstack{$0.74$\\{\scriptsize $[0.64, 0.85]$}} & \shortstack{$1.68$\\{\scriptsize $[1.41, 1.95]$}} & \shortstack{$0.70$\\{\scriptsize $[0.60, 0.80]$}}\\[3pt]
\bottomrule
\end{tabular}

\end{table}

\begin{figure}[htbp]
\centering\includegraphics[width=.98\linewidth]{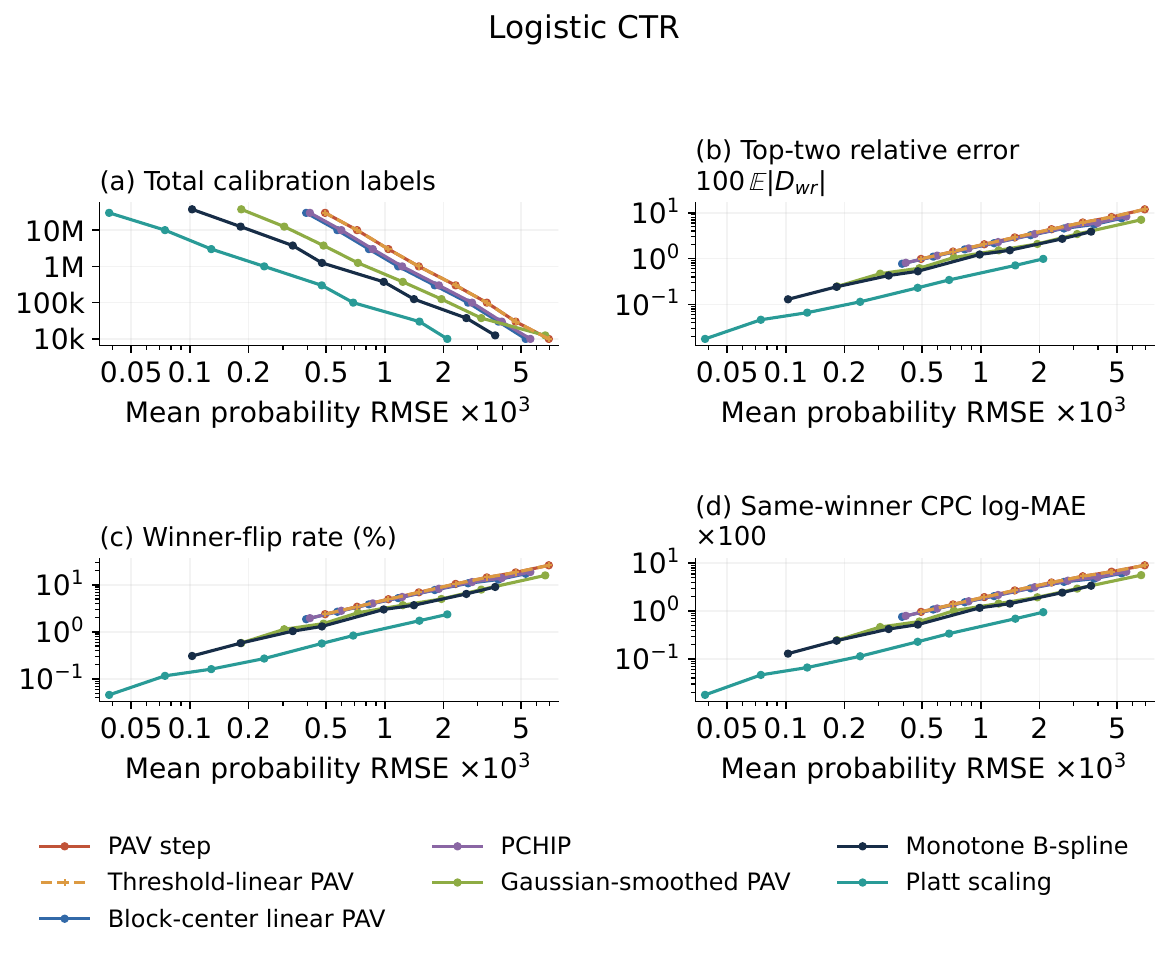}
\caption{Logistic: mean probability RMSE versus resources and auction
errors. Same metrics and labeling as Figure~\ref{fig:curves-wavy}.}
\label{fig:curves-logistic}
\end{figure}

\begin{figure}[p]
\centering\includegraphics[width=.98\linewidth]{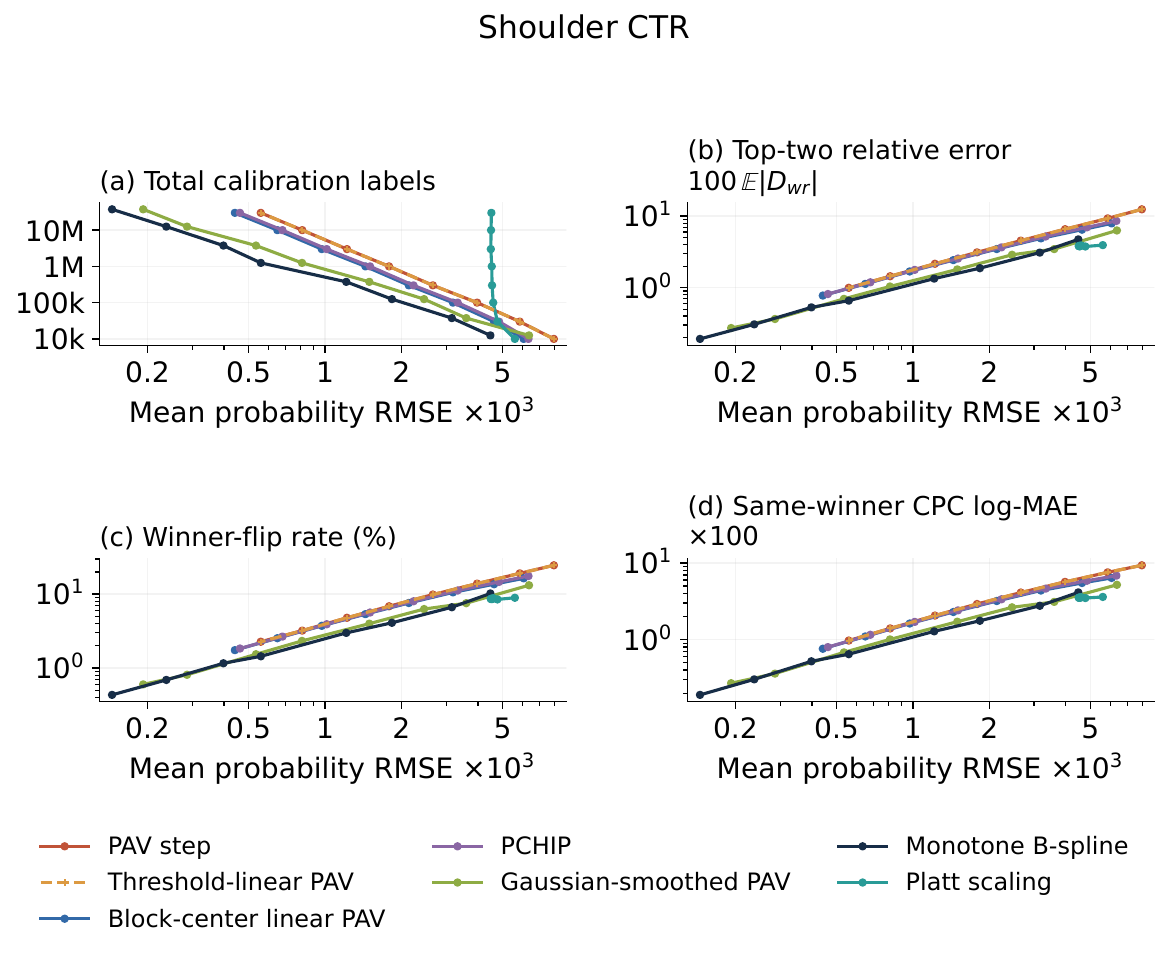}
\caption{Shoulder: a smooth slope transition changes the relative
behavior of the fitted families. All 30 seeds are retained.}
\label{fig:curves-shoulder}
\end{figure}

\begin{figure}[p]
\centering\includegraphics[width=.98\linewidth]{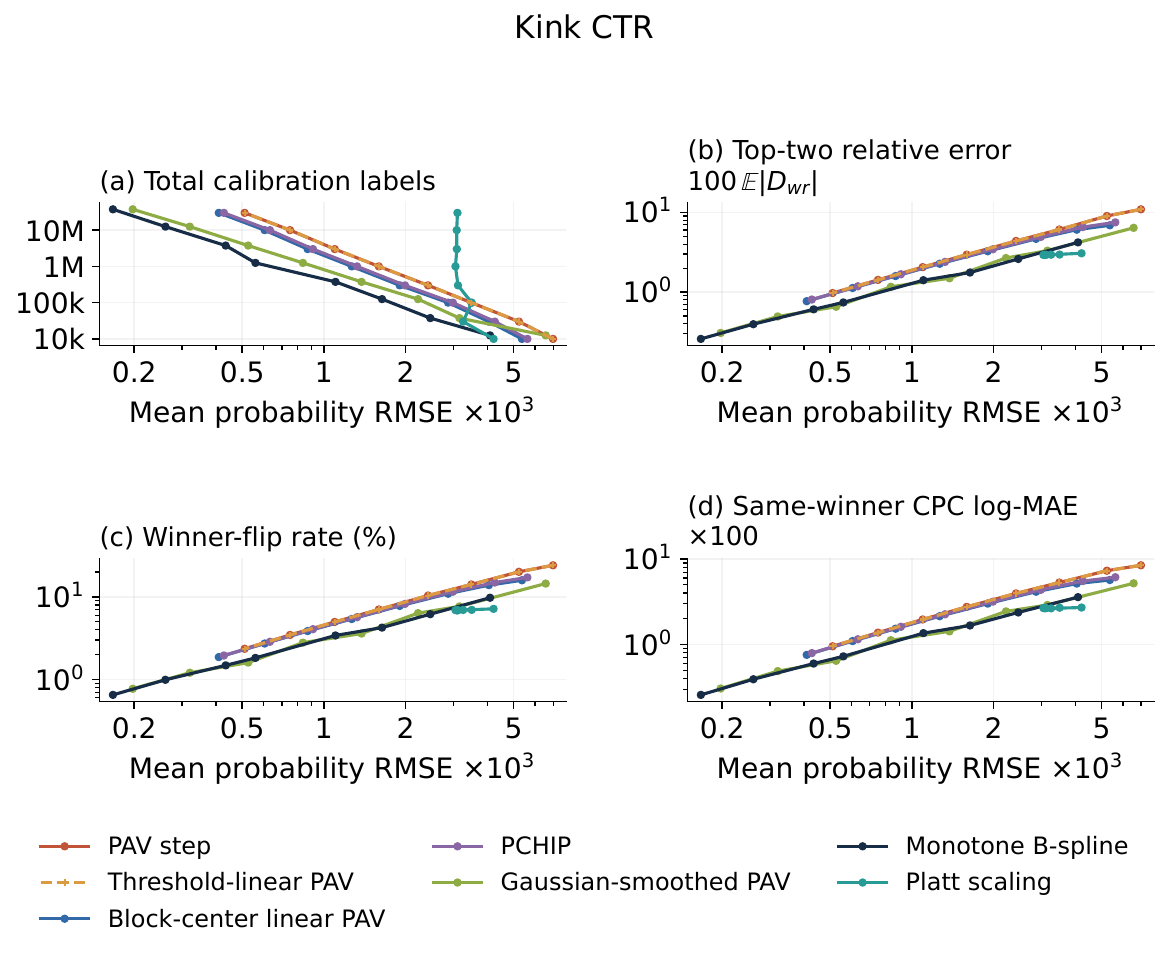}
\caption{Kink: the true curve is monotone and continuous with a derivative
change. Flexible smoothers (monotone B-spline and Gaussian-smoothed PAV) still
reduce label budgets and auction errors relative to step PAV, whereas
misspecified Platt scaling stalls and local PCHIP remains close to PAV.}
\label{fig:curves-kink}
\end{figure}

Figures~\ref{fig:curves-logistic}--\ref{fig:curves-kink} use the same
protocol and 30 fitted seeds as Wavy.
Platt has the correct form for Logistic; nonlinear truths can leave
approximation error even with many labels. The curves report observed
finite-sample behavior and establish no universal ranking or convergence
rate. 

\clearpage
\clearpage
\clearpage

\section{Oracle-matched mechanism check}
\label{app:mechanism}
This explanatory comparison uses a separate Wavy/$80\text{k}$ diagnostic:
ten paired fitted seeds, each facing 14,000 auctions of 200 candidates
with the same support and bid distribution as \eqref{eq:scoregen}.
Gaussian bandwidth is chosen using synthetic truth on the increasing-RMSE
branch beyond the best bandwidth, to match the same step fit's population
probability RMSE. Independent auction scores check matching. This is an
oracle diagnostic, not the validation-selected method in the main curve study.
The diagnostic smoother uses a periodic FFT Gaussian filter on $[-3,3]$,
with interior monotonicity checks; the main study uses the positive-kernel
implementation defined above. The largest fit-level relative RMSE gap on those independent scores is
$0.58\%$.

\begin{table}[htbp]
\centering\small
\caption{Ten paired Wavy/80k fits: independently measured test RMSE,
all-auction ranking metrics, and same-winner CPC errors. Log-error magnitudes multiply by 100.}
\label{tab:matched}
\begin{tabular}{lrrrr}
\toprule
Map & RMSE$\times10^3$ & $100\E|D_{wr}|$ & Flips(\%) & CPC log-MAE$\times100$\\
\midrule
PAV step & 3.767 & 6.21 & 13.44 & 5.38\\
Oracle-matched smoother & 3.765 & 2.47 & 5.81 & 2.37\\
\bottomrule
\end{tabular}

\end{table}

Table~\ref{tab:matched} summarizes the ten paired fits. The paired step-minus-smoother flip difference is
$7.636\pm1.506$ percentage points (95\% $t$-interval); the CPC log-MAE
difference is $3.012\pm0.550$ in the table's units. The plotted seed 1
pair in Figure~\ref{fig:isotonic-case} was selected to illustrate an
internal transition and is not an auction-selected pair.

A narrower intervention limits changes to neighborhoods of PAV knots:
a uniform-kernel ramp of half-width 0.002, evaluated across five paired
fitted seeds with 16,000 auctions each, reduces winner flips by only
0.190 percentage points and same-winner CPC log-MAE by 0.056, with about a 1\%
relative probability-RMSE change. This negative finding limits attribution:
broad matched smoothing changes transitions and plateaus together,
so it does not identify separate causal jump and plateau contributions.

\end{document}